\documentclass[aps,prl,twocolumn,superscriptaddress,nofootinbib,floatfix]{revtex4-2}

\usepackage{amsmath,amssymb,amsfonts,bm}
\usepackage{graphicx}
\usepackage{xcolor}
\usepackage[colorlinks=true,linkcolor=blue!60!black,citecolor=blue!60!black,urlcolor=blue!60!black]{hyperref}
\usepackage{mathrsfs}

\newcommand{\res}{\mathrm{res}}

\begin{document}

\title{High-Precision Self-Consistent Self-Force Evolution and First Post-Adiabatic Dephasing of Scalar-Charge Inspirals}

\author{Han Wu}
\thanks{These authors contributed equally to this work.}
\author{Cheng-hao Yan}
\thanks{These authors contributed equally to this work.}
\author{Jian-hua He}
\thanks{Corresponding author: \href{mailto:hejianhua@nju.edu.cn}{hejianhua@nju.edu.cn}}
\affiliation{School of Astronomy and Space Science, Nanjing University, Nanjing 210023, Jiangsu, P.~R.~China}
\affiliation{Key Laboratory of Modern Astronomy and Astrophysics (Nanjing University), Ministry of Education, Nanjing 210023, Jiangsu, P.~R.~China}

\date{\today}

\begin{abstract}
We present a high-precision, self-consistent self-force evolution of a scalar charge in Schwarzschild spacetime, using a $(1+1)$-dimensional time-domain effective-source framework. By retaining the linearized acceleration response, this framework is complete through first post-adiabatic (1PA) order for quasicircular inspirals, with omitted terms and changes to the window functions entering only at 2PA order. We evolve a long-term inspiral spanning $98.55$ orbits ($T=15000M$) in the strong-gravity regime at an effective mass ratio of $\eta=0.01$. The estimated phase errors from multipole truncation and the omitted source are $3.23\times10^{-6}$ and $-1.78\times10^{-6}\ \mathrm{rad}$, respectively. This level of precision unambiguously resolves both a lag of $0.0224\ \mathrm{rad}$ in the osculating-geodesic (OSC) dephasing and a lead of $0.1908\ \mathrm{rad}$ in the adiabatic dephasing. By comparing with evolutions at $\eta/2$, we further confirm the 1PA nature of the OSC dephasing. To our knowledge, this is the first self-consistent simulation achieving robust, error-bounded isolation of 1PA dephasing, quantitatively demonstrating that both inspiral-history and acceleration feedback are crucial for sub-radian accurate extreme-mass-ratio inspiral (EMRI) waveforms.
\end{abstract}

\maketitle

\noindent\textbf{Introduction.}
Space-based gravitational-wave detectors such as LISA will observe extreme-mass-ratio inspirals (EMRIs) over $10^{4}$--$10^{5}$ strong-field cycles~\cite{babak2017,amaro2023}. Extracting these signals via matched filtering typically requires sub-radian phase accuracy across the observation, with exact tolerances set by detector noise and signal-to-noise ratio~\cite{lindblom2008,lisa2025}. Because the compact secondary interacts with its own curvature-backscattered field, its motion is governed by a nonlocal self-force depending on the particle's entire causal past history~\cite{mino1997,quinn1997,ppv2011,barackpound2019}.

Practical EMRI waveform models therefore introduce orbital-evolution approximations. The adiabatic (0PA) scheme evolves orbital constants using orbit-averaged dissipative rates~\cite{mino2003,hughes2005,isoyama2022}, whereas the osculating-geodesic (OSC) method represents a forced trajectory by its instantaneous tangent geodesic~\cite{poundpoisson2008}. Interpolating the self-force from geodesic tables retains conservative and oscillatory effects in OSC, yet replaces the true inspiral history with that of the tangent geodesic~\cite{warburton2012,osburn2016,lynch2022}. Two-timescale (2TS) expansions instead separate fast orbital phases from slow inspiral drift, incorporating slow-inspiral history order by order in the mass ratio~\cite{hinderer2008,miller2021}. At first post-adiabatic (1PA) order, the quasicircular model of Ref.~\cite{wardell2023} uses second-order fluxes at infinity~\cite{warburton2021} yet omits subleading horizon fluxes, memory distortion, and energy-balance corrections~\cite{cunningham2025,upton2026}. Moreover, numerical-relativity comparisons have so far probed mass ratios of $10{:}1$ and $20{:}1$~\cite{wardell2023,iglesias2026}, calling for an independent benchmark in the extreme-mass-ratio regime.

Self-consistent evolution provides this benchmark by coupling the field and accelerated worldline directly in the time domain, free of timescale separation or geodesic-history replacement~\cite{pound2010,diener2012,wittek2024}. Because Lorenz-gauge gravitational evolutions on Schwarzschild spacetime~\cite{baracklousto2005,baracksago2007} can excite growing gauge modes in the monopole and even-parity dipole sectors~\cite{dolanbarack2013}, self-consistent studies have so far focused on $(3+1)$-dimensional scalar-charge models. Diener \emph{et al.}~\cite{diener2012} evolved eccentric inspirals with a geodesic puncture, finding high-frequency self-force noise peaking at $\sim 2\%$ near periastron in a separate geodesic test. Wittek \emph{et al.}~\cite{wittek2024} instead combined worldtube excision with an accelerated puncture, tracking $69$ orbits at effective mass ratio $\epsilon=0.005$ (in their notation) after a $1500M$ geodesic relaxation and gradual force turn-on. In a separate $\sim 41$-orbit convergence test at $\epsilon=0.01$ aligned at fixed orbital frequency, varying the worldtube radius yielded $0.2$--$1\,\mathrm{rad}$ phase differences relative to their smallest-tube run. While their simulations resolved post-adiabatic effects, sensitivity to the fitting-polynomial degree limited the extraction of individual post-adiabatic terms. Resolving smaller worldtubes to reduce phase errors poses steep three-dimensional computational challenges.

In this Letter, we overcome these challenges with a $(1+1)$-dimensional spherical-harmonic time-domain effective-source framework~\cite{companionPRD}. Concentrating spatial resolution along a single hyperboloidal radial coordinate reaches future null infinity $\mathcal{I}^{+}$ directly without outer boundary conditions, while precomputed Chebyshev source tables and co-discretized stationary initial data eliminate runtime angular projections and suppress startup transients. To evolve the coupled system explicitly without multi-mode iterations, we retain the effective-source acceleration response through first order in the effective mass ratio $\eta$.
For slowly evolving quasicircular inspirals, both the omitted source terms and the window-function dependence of the compensated effective source enter only at 2PA order, thereby preserving the complete 1PA orbital phase. Throughout, we use geometrized units ($G = c = 1$), metric signature $(-,+,+,+)$.

\noindent\textbf{High-precision $(1+1)$-dimensional self-consistent framework.}
Consider a point particle of scalar charge $q$ and dynamical rest mass $\mu$ moving along a timelike equatorial worldline $\gamma$ [$x_{p} \equiv z(\tau)$, $\theta_{p}=\pi/2$] in a Schwarzschild spacetime of mass $M$. In the Detweiler--Whiting effective-source formulation~\cite{dw2003,vega2008,vega2011}, we subtract a windowed local singular approximation $\Phi^{P} = W\tilde\Phi^{S}$ from the retarded field $\Phi^{\mathrm{ret}}$ to evolve a residual field $\Phi^{\res} = \Phi^{\mathrm{ret}} - \Phi^{P}$ that is differentiable at the particle and satisfies
\begin{equation}
\Box\Phi^{\res} = \mathcal{S} \equiv -4\pi q \int_{\gamma}\delta\bigl(x, z(\tau)\bigr)\,\mathrm{d}\tau - \Box\bigl(W\tilde\Phi^{S}\bigr)\,,
\label{eq:res-eq}
\end{equation}
where $W(r - r_{p}) = \exp[-((r - r_{p})/(2M))^{8}]$ localizes the puncture around the particle radius $r_{p}$ while leaving the gradient of the Detweiler--Whiting regular field $\Phi^{R}$ invariant on the worldline, $\nabla_{\alpha}\Phi^{\res}|_{x_{p}} = \nabla_{\alpha}\Phi^{R}|_{x_{p}}$. Introducing the normalized residual-field gradient $\varphi_{\alpha} \equiv \nabla_{\alpha}\Phi^{\res}|_{x_{p}}/q$, the effective mass ratio $\eta \equiv q^{2}/(\mu_{0}M)$ defined from the initial mass $\mu_{0}$ (which plays the role of the small mass ratio in gravitational EMRIs), and the normalized dynamical rest mass $m_{p} \equiv \mu/\mu_{0}$, the particle obeys
\begin{equation}
a^{\alpha} = \kappa M\bigl(g^{\alpha\beta} + u^{\alpha}u^{\beta}\bigr)\varphi_{\beta}\,, \qquad
\frac{\mathrm{d}m_{p}}{\mathrm{d}\tau} = -\eta M\,u^{\alpha}\varphi_{\alpha}\,,
\label{eq:eom}
\end{equation}
with $\kappa \equiv \eta/m_{p}$ and $u^{\alpha} = \mathrm{d}z^{\alpha}/\mathrm{d}\tau$. Expanding $\Phi^{\res} = r^{-1}\sum_{\ell m}\Psi_{\ell m}Y_{\ell m}(\theta,\phi)$ reduces Eq.~\eqref{eq:res-eq} to decoupled $(1+1)$-dimensional radial wave equations for all even-$(\ell + m)$ modes (by equatorial symmetry) through multipole cutoff $L$. We discretize these equations on a uniform tortoise-coordinate interior grid joined smoothly to an outer hyperboloidal compactified layer reaching $\mathcal{I}^{+}$, using eighth-order interior and fourth-order boundary summation-by-parts (SBP) finite differences with simultaneous-approximation-term (SAT) horizon penalties~\cite{zenginoglu2008,companionPRD}. To couple the worldline synchronously to this interior grid, we parameterize it by coordinate time $T=t$, with orbital frequency $\Omega \equiv \mathrm{d}\phi_p/\mathrm{d}T = u^\phi/u^t$.

\begin{figure}[t]
\centering
\includegraphics[width=\columnwidth]{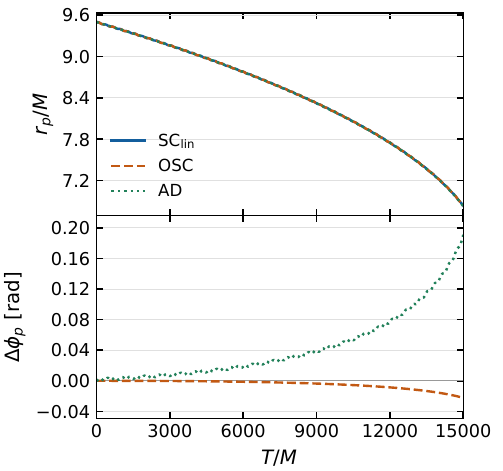}
\caption{Strong-field inspiral from a circular orbit at $r_{p,0}=9.5M$ with $\eta=0.01$. The upper panel compares $r_p(T)/M$ for the linearized self-consistent ($\mathrm{SC}_{\mathrm{lin}}$, blue), osculating-geodesic (OSC, orange), and adiabatic (AD, green) evolutions, while the lower panel shows the equal-time phase shifts $\Delta\phi_p^X(T)=\phi_p^X(T)-\phi_p^{\mathrm{SC}_{\mathrm{lin}}}(T)$ for $X=\mathrm{OSC},\mathrm{AD}$.}
\label{fig:evolution}
\end{figure}

To make long-term, high-precision $(1+1)$-dimensional self-consistent evolution practical, we introduce four key methodological advances~\cite{companionPRD}:
(i) \emph{Quotient-ring fifth-order puncture.} We construct a fifth-order accelerated singular field (P5A, through third order in the local separation $\varepsilon$ and third proper-time covariant derivative $D_{\tau}^{3}a^{\alpha}$) yielding a $C^{1}$ effective source (S5A) and $C^{3}$ residual field. Rather than manipulating explicit coordinate expansions (which swell to $\sim 10^{9}$ expression-tree nodes and $\sim 10^{20}$ operations across a source table), we propagate all Synge world-function algebra numerically as fixed-length coefficient tuples on truncated quotient rings.
(ii) \emph{Linear acceleration response (S5A-lin).} Because the wave operator contains two derivatives, it raises the highest derivative order of the acceleration from three in the puncture field $\Phi^{P}$ to five in the full effective source $\mathcal S$. Holding the particle's position and velocity fixed, we differentiate $\mathcal S$ with respect to $A_j=D_\tau^j a$ ($j=0,\ldots,5$) and expand $\mathcal S$ as
\begin{equation}
\begin{aligned}
 \mathcal S &= G+\sum_{j=0}^5 C_{j\alpha} A_j^\alpha
                 +O(\mathbf A^2), \\
 G &=\mathcal S|_{\mathbf A=0},\quad
 C_{j\alpha}=\left.\frac{\partial\mathcal S}{\partial A_j^\alpha}
                     \right|_{\mathbf A=0}.
\end{aligned}
\label{eq:A0}
\end{equation}
Combining the resulting six linear responses via the circular connection yields
\begin{equation}
q^{\rm lin}_{\ell m} = G_{\ell m} + w_{r}B^{r}_{\ell m} + w_{\phi}B^{\phi}_{\ell m}\,,
\label{eq:A0-modal}
\end{equation}
where $q_{\ell m}=(r-2M)\int\mathcal S\,Y_{\ell m}^*\,\mathrm d\Omega$ denotes the modal effective source, $G_{\ell m}$ is the projection of the geodesic source $G$, and $\mathbf{w}=(w_r,w_\phi)^T$ parameterizes the acceleration via $a=P\mathbf w$~\cite{companionPRD}. In units $M=1$, we construct $P$ from the $r,\phi$ columns of $g^{\alpha\beta}+u^\alpha u^\beta$ and set $u_c^\phi=1/(R\sqrt{R-3})$ at the instantaneous radius $R=r_p$. The circular connection then acts on $\mathbf w$ via the matrix $\mathsf H$, which has off-diagonal entries $\mathsf H_{12}=-u_c^\phi/R$ and $\mathsf H_{21}=(R-3)u_c^\phi$ with zero diagonal. We apply $A_j\simeq P \mathsf H^j\mathbf w$ to form $B^{r,\phi}$ prior to harmonic projection~\cite{companionPRD}, evaluating $P$ and $\mathbf w$ with the instantaneous velocity and field gradient at each fourth-order Runge--Kutta (RK4) stage. Along slowly evolving quasicircular inspirals with orbital eccentricity $e=O(\eta)$ away from plunge, the S5A-lin approximation leaves an $O(\eta^2)$ residual in the charge-normalized source.
(iii) \emph{Two-tier Chebyshev tables.} We interpolate the corotating modal profiles over $(r_p,u^r,u^\phi-u_c^\phi)$ using a precomputed 375-term mother table, which achieves a maximum scaled value discrepancy below $3.41\times10^{-11}$ on the validation sets, and contract it on the fly into an 18-term local child approximation with $E_\infty^X\le7.48\times10^{-15}$ along the test path, where $E_\infty^X$ denotes the peak child-to-mother discrepancy normalized by the peak mother amplitude for each $X\in\{G,B^r,B^\phi\}$~\cite{companionPRD}.
(iv) \emph{Co-discretized stationary initial data.} Launching from zero initial data excites a slow monopole tail, which yields a relaxation time of $\simeq5.6\times10^{4}M$ for the relative field error to fall below $10^{-6}$~\cite{companionPRD}. We instead initialize every mode directly from a frequency-domain (FD) stationary solution sharing the exact discrete SBP--SAT spatial operator. Exploiting the linearity of Eq.~\eqref{eq:A0-modal}, we solve for three stationary amplitudes $\widetilde\psi_{\ell m}^{\,b}$, $b\in\{G,r,\phi\}$, on the hyperboloidal slice once and close the initial acceleration coefficients $\mathbf{w}$ algebraically via a well-conditioned $2 \times 2$ linear system (two-norm condition number $1.001455$ at $r_{p,0}=9.5M$),
\begin{equation}
\bigl[\mathsf{I}_{2} - \kappa\,\mathsf{Q}\mathsf{U}\bigr]\mathbf{w} = \kappa\,\mathsf{Q}\,\mathbf{g}^{G}\,.
\label{eq:closure}
\end{equation}
Here $\mathbf{g}=(\varphi_t,\varphi_r,\varphi_\phi)^T=\mathbf{g}^G+\mathsf{U}\mathbf{w}$ collects the normalized worldline gradient, with $\mathbf{g}^G$ extracted from $\widetilde\psi_{\ell m}^{\,G}$ and the columns of $\mathsf{U}$ from $\widetilde\psi_{\ell m}^{\,r,\phi}$. By dropping the time column of the projector in Eq.~\eqref{eq:eom}, we define the operator $\mathsf{Q}$ through the relation $\mathbf{w} = \kappa \mathsf{Q} \mathbf{g}$ (in units $M = 1$). This relation provides the matched initial data for both the field and its conjugate momentum at $T = 0$.

\noindent\textbf{Orbital dephasing over $98.55$ orbits.}
We compare three inspirals launched from the same circular orbit ($r_{p,0}=9.5M$, $e_0=0$) at $\eta=0.01$. For the self-consistent benchmark ($\mathrm{SC}_{\mathrm{lin}}$), we integrate Eqs.~\eqref{eq:res-eq} and~\eqref{eq:eom} with the linearized source~\eqref{eq:A0-modal} and stationary initial data~\eqref{eq:closure}, using unweighted mode sums through $L=80$, radial spacing $h=0.025M$, and RK4 step $\Delta T=0.00625M$. By comparison, OSC interpolates both conservative and dissipative self-forces from an eccentric-geodesic FD table with fitted high-$\ell$ tails, whereas AD evolves a sequence of circular geodesics using only the circular-geodesic dissipative self-force. Both geodesic force tables employ the fifth-order geodesic puncture~\cite{companionPRD}.

To compare orbital phasing at equal coordinate time, we define $\Delta\phi_p^X=\phi_p^X-\phi_p^{\mathrm{SC}_{\mathrm{lin}}}$ for $X=\mathrm{OSC},\mathrm{AD}$. By $T=15000M$, $\mathrm{SC}_{\mathrm{lin}}$ accumulates $619.21\ \mathrm{rad}$ and reaches $r_p=6.835535M$ (Fig.~\ref{fig:evolution} and Table~\ref{tab:endpoints}).

\begin{table}[tbp]
\caption{Orbital states at $T=15000M$ for $\eta=0.01$, $r_{p,0}=9.5M$, and $e_0=0$. Positive $\Delta\phi_p$ denotes a phase advance relative to $\mathrm{SC}_{\mathrm{lin}}$.}
\label{tab:endpoints}
\begin{ruledtabular}
\begin{tabular}{lrrrr}
Scheme & $\phi_{p}\ [\mathrm{rad}]$ & $\Delta\phi_{p}\ [\mathrm{rad}]$ & $r_{p}/M$ & $M\Omega$ \\
\hline
$\mathrm{SC}_{\mathrm{lin}}$ (ref.) & $619.21172$ & $0$ & $6.835535$ & $5.5953 \times 10^{-2}$ \\
OSC & $619.18936$ & $-0.0224$ & $6.836274$ & $5.5944 \times 10^{-2}$ \\
AD & $619.40254$ & $+0.1908$ & $6.826865$ & $5.6062 \times 10^{-2}$ \\
\end{tabular}
\end{ruledtabular}
\end{table}

\emph{Osculating-geodesic evolution.} Relative to $\mathrm{SC}_{\mathrm{lin}}$, OSC accumulates a growing phase lag of $8.46\times10^{-4}\ \mathrm{rad}$ at $5000M$, $4.88\times10^{-3}\ \mathrm{rad}$ at $10000M$, and $0.0224\ \mathrm{rad}$ at $15000M$, where its orbital radius remains larger by $7.40\times10^{-4}M$ (evaluated from unrounded values). 


\emph{Adiabatic evolution.} By construction, AD omits the conservative self-force, orbital-timescale variations in the dissipative force, and the small radiation-reaction eccentricity (which reaches about $3.9\times10^{-3}$ in both $\mathrm{SC}_{\mathrm{lin}}$ and OSC~\cite{companionPRD}). Consequently, AD leads $\mathrm{SC}_{\mathrm{lin}}$ by $0.1908\ \mathrm{rad}$ and OSC by $0.2132\ \mathrm{rad}$ at $T=15000M$.

\begin{figure}[t]
\centering
\includegraphics[width=\columnwidth]{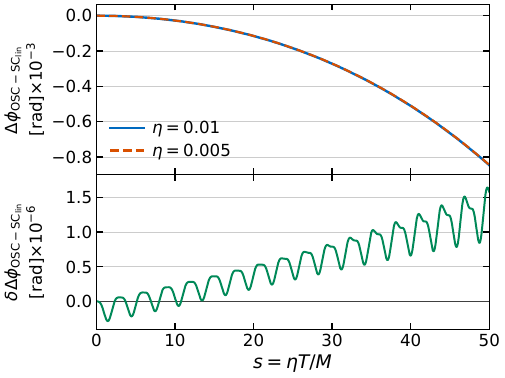}
\caption{Phase difference $\Delta\phi_{\mathrm{OSC}-\mathrm{SC}_{\mathrm{lin}}}$ as a function of slow time $s=\eta T/M$ for $\eta=0.01$ and $\eta=0.005$ (upper panel). The lower panel shows the residual $\delta\Delta\phi_{\mathrm{OSC}-\mathrm{SC}_{\mathrm{lin}}}$ ($\eta=0.005$ minus $\eta=0.01$), combining a small $O(\eta)$ secular 2PA drift with fast radial oscillations.}
\label{fig:osc-scaling}
\end{figure}

\noindent\textbf{Phase scaling toward the EMRI limit.}
To test how the orbital dephasing scales toward the EMRI limit, we repeat the evolutions at $\eta=0.005$ and first examine the osculating-geodesic phase shift, denoted below by $\Delta\phi_{\mathrm{OSC}-\mathrm{SC}_{\mathrm{lin}}}\equiv\Delta\phi_p^{\mathrm{OSC}}=\phi_p^{\mathrm{OSC}}-\phi_p^{\mathrm{SC}_{\mathrm{lin}}}$. Because both OSC and $\mathrm{SC}_{\mathrm{lin}}$ share the same leading $O(\eta)$ geodesic self-force and differ at $O(\eta^2)$ due to worldline acceleration and past inspiral history, their equal-time phase difference scales as $O(\eta^2)$ over short times. This scaling is confirmed in Table~\ref{tab:osc-scaling} (left): halving $\eta$ reduces $\lvert\Delta\phi_{\mathrm{OSC}-\mathrm{SC}_{\mathrm{lin}}}\rvert$ by roughly a factor of four across the four sampled times through $T=500M$. However, over the radiation-reaction timescale $T/M=O(\eta^{-1})$, an $O(\eta^2)$ dissipative self-force mismatch accumulates into an $\eta$-independent $O(1)$ phase shift. This $\eta$-independence is demonstrated in Fig.~\ref{fig:osc-scaling} and Table~\ref{tab:osc-scaling} (right): as a function of slow time $s=\eta T/M$, the $\eta=0.01$ and $\eta=0.005$ curves nearly coincide through $s=50$ ($T=5000M$ at $\eta=0.01$ and $10000M$ at $\eta=0.005$). At $s=50$, the phase lag changes by only $0.187\%$ (from $0.84615$ to $0.84457\ \mathrm{mrad}$), and the relative $L_2$ difference over $0\le s\le 50$ is $0.197\%$. These results directly verify that the $\mathrm{OSC}$--$\mathrm{SC}_{\mathrm{lin}}$ dephasing is a genuine 1PA effect.

\begin{table*}[t]
\caption{Effective-mass-ratio scaling of $\Delta\phi_{\mathrm{OSC}-\mathrm{SC}_{\mathrm{lin}}}=\phi_p^{\mathrm{OSC}}-\phi_p^{\mathrm{SC}_{\mathrm{lin}}}$ at fixed coordinate time $T$ (left) and fixed slow time $s=\eta T/M$ (right). The ratios are $\Delta\phi_{\mathrm{OSC}-\mathrm{SC}_{\mathrm{lin}}}(0.005)/\Delta\phi_{\mathrm{OSC}-\mathrm{SC}_{\mathrm{lin}}}(0.01)$ on the left and $\Delta\phi_{\mathrm{OSC}-\mathrm{SC}_{\mathrm{lin}}}(0.01)/\Delta\phi_{\mathrm{OSC}-\mathrm{SC}_{\mathrm{lin}}}(0.005)$ on the right, evaluated from unrounded values.}
\label{tab:osc-scaling}
\begin{ruledtabular}
\begin{tabular}{rrrr@{\hspace{3em}}rrrr}
\multicolumn{4}{c}{Fixed-$T$ phase shift $\Delta\phi_{\mathrm{OSC}-\mathrm{SC}_{\mathrm{lin}}}$ [$\mu$rad]} &
\multicolumn{4}{c}{Fixed-$s$ phase shift $\Delta\phi_{\mathrm{OSC}-\mathrm{SC}_{\mathrm{lin}}}$ [mrad]} \\
$T/M$ & $\eta=0.01$ & $\eta=0.005$ & Ratio & $s$ & $\eta=0.01$ & $\eta=0.005$ & Ratio \\
\hline
50 & $+0.01379$ & $+0.00358$ & $0.25962$ & 10 & $-0.02729$ & $-0.02723$ & $1.00187$ \\
100 & $-0.04415$ & $-0.01013$ & $0.22939$ & 20 & $-0.11474$ & $-0.11436$ & $1.00333$ \\
200 & $-0.88911$ & $-0.21792$ & $0.24509$ & 30 & $-0.27198$ & $-0.27119$ & $1.00291$ \\
500 & $-6.58145$ & $-1.61790$ & $0.24583$ & 40 & $-0.51031$ & $-0.50965$ & $1.00130$ \\
 &  &  &  & 50 & $-0.84615$ & $-0.84457$ & $1.00187$ \\
\end{tabular}
\end{ruledtabular}
\end{table*}

For comparison, the adiabatic-to-osculating phase difference $\Delta\phi_{\mathrm{AD-OSC}}\equiv\phi_p^{\mathrm{AD}}-\phi_p^{\mathrm{OSC}}$ scales as $O(\eta)$ over short fixed times ($T\le 500M$) because AD omits the $O(\eta)$ conservative and oscillatory self-forces. At fixed dimensionless semi-latus rectum $p$, however, AD reaches each $p$ earlier and thus lags OSC: as $p$ decreases from $9.0$ to $7.0$, this lag grows from $0.077$ to $0.42\ \mathrm{rad}$ and changes by less than $0.5\%$ upon halving $\eta$, consistent with a 1PA contribution (tabulated in Ref.~\cite{companionPRD}).

For the self-consistent inspiral, the $O(\eta^2)$ residual in the charge-normalized S5A-lin source yields an $O(\eta^3)$ acceleration perturbation along a common worldline. When the full moving S5A and S5A-lin orbits evolve independently, axial symmetry ensures that the retarded field depends only on the azimuth traversed between emission and observation. With matched initial data, rapid decay of the retarded response together with radial orbital stability keeps their phase difference $\phi_p^{\rm full}-\phi_p^{\rm lin}=O(\eta)$ at fixed $s$. S5A-lin thus preserves the complete 1PA phase of the moving P5A model, with both source truncation and window-function changes entering at 2PA order (Appendix~E of Ref.~\cite{companionPRD}).

\noindent\textbf{Precision verification and error budget.}
We quantify the phase impact of both numerical resolution and the S5A-lin approximation~\cite{companionPRD}.
(1) \emph{Multipole truncation.} At $T = 15000M$, the six unweighted $\mathrm{SC}_{\mathrm{lin}}$ evolutions with $L \in \{30,40,50,60,80,100\}$ give a fitted phase exponent $\zeta_{\phi} = 2.9336$, consistent with the $O(L^{-3})$ gradient-tail scaling of our fifth-order puncture. For the fixed S5A-lin source, the $L=80$ phase differs from its $L \to \infty$ extrapolation by $3.23\times10^{-6}\ \mathrm{rad}$.
(2) \emph{Discretization and ODE integration.} For $\mathrm{SC}_{\mathrm{lin}}$ with weighted $L=80$ sums over $0 \le T \le 500M$, halving both $h$ and $\Delta T$ changes $\phi_p$ by $3.63\times10^{-12}\ \mathrm{rad}$ at $T=500M$. At $T = 15000M$, two different OSC ODE integrators agree to $1.2 \times 10^{-11}\ \mathrm{rad}$, while step-size refinement shifts $\phi_{p}$ by $2 \times 10^{-11}\ \mathrm{rad}$ (OSC) and $\le 10^{-9}\ \mathrm{rad}$ (AD).
(3) \emph{Precomputed force tables.} Rebuilding the eccentric OSC force table on a refined grid in dimensionless semi-latus rectum $p$ and eccentricity $e$ ($17{\times}5 \to 21{\times}7$) or with higher multipole and radial sideband cutoffs and more time samples per radial period [$(L, \lvert n\rvert_{\max}, N_{t}) = (80, 18, 64) \to (100, 24, 128)$] shifts $\phi_{p}(15000M)$ by $8.8 \times 10^{-10}$ and $-3.7 \times 10^{-9}\ \mathrm{rad}$, respectively, indicating an OSC table uncertainty of $\lesssim 5 \times 10^{-9}\ \mathrm{rad}$. For AD, uniform flux rescaling $\varphi_{t} \to (1 + \delta_f)\varphi_{t}$ gives the closed-form sensitivity $K_{\mathrm{AD}} = T\Omega^{\rm AD}(T)-\phi_p^{\rm AD}(T) = 221.526\ \mathrm{rad}$ (verified numerically to $0.05\%$)~\cite{companionPRD}. Multiplying $K_{\mathrm{AD}}$ by the $1.51\times10^{-7}$ relative benchmark difference in $\varphi_t$ for the AD force table at $r_p=6M$ gives an estimated phase uncertainty of $3.35\times10^{-5}\ \mathrm{rad}$, well below the $0.1908\ \mathrm{rad}$ AD phase advance in Table~\ref{tab:endpoints}.
(4) \emph{S5A-lin approximation.} On a circular orbit at $r_p=6M$ with $\eta=0.01$ and unweighted $L=100$, the field and its gradients agree with the full nonlinear circular S5A fixed-point (Picard) solution~\cite{companionPRD} with a maximum relative difference of $5.54\times10^{-8}$. Along the $\mathrm{SC}_{\mathrm{lin}}$ inspiral, we evolve the linear field and orbital perturbations sourced by the omitted terms in the effective source, which yields a phase error of $-1.78 \times 10^{-6}\,\mathrm{rad}$ at $T = 15000M$. The negative sign indicates a phase lag relative to $\mathrm{SC}_{\mathrm{lin}}$. Finally, reducing the window width from $2M$ to $1.75M$ and $1.50M$ at fixed physical initial data produces maximum phase lags of $2.89\times10^{-11}$ and $6.77\times10^{-11}\ \mathrm{rad}$, respectively, over $0\le T\le 500M$ (unweighted $L=80$), confirming negligible spurious window dependence~\cite{companionPRD}.

\noindent\textbf{Outlook.}
We have demonstrated a high-precision, complete 1PA self-consistent evolution over $T=15000M$ ($98.55$ strong-field orbits), achieving sub-$10^{-5}\ \mathrm{rad}$ cumulative phase accuracy across both numerical and source-truncation uncertainties. At this precision, we unambiguously resolve the phase differences among the self-consistent, osculating-geodesic, and adiabatic evolutions: OSC lags $\mathrm{SC}_{\mathrm{lin}}$ by $0.0224\ \mathrm{rad}$, whereas AD leads it by $0.1908\ \mathrm{rad}$. Crucially, halving $\eta$ from $0.01$ to $0.005$ collapses $\Delta\phi_{\mathrm{OSC}-\mathrm{SC}_{\mathrm{lin}}}$ onto a single curve at fixed slow time $s$ (within $0.2\%$ over $0\le s\le 50$), directly confirming that approximating the self-force along the accelerated inspiraling worldline with instantaneous tangent geodesics produces a mass-ratio-independent 1PA phase error. Although OSC retains the full conservative and oscillatory first-order self-force, this 1PA dephasing already accumulates before the innermost stable circular orbit, underscoring that capturing inspiral-history and acceleration feedback is essential for sub-radian EMRI waveforms. Together, these results establish a clean dynamical benchmark for approximate orbital-evolution schemes in the scalar-charge model. For gravitational inspirals, the evolving first-order metric perturbation generates a quadratic source for the second-order field. Regularizing this source along the accelerated worldline would open the way to an independent time-domain test of two-timescale predictions for the 1PA phase. A detailed analysis is left for future work.

\begin{acknowledgments}
This work is supported by the National Key R\&D Program of China (Grant No.~2021YFC2203002) and the National Natural Science Foundation of China (Grant No.~12475058).
\end{acknowledgments}

\bibliography{references}

@article{poundpoisson2008,
  author  = {Pound, Adam and Poisson, Eric},
  title   = {Osculating orbits in {S}chwarzschild spacetime, with an application to extreme mass-ratio inspirals},
  journal = {Phys. Rev. D},
  volume  = {77},
  pages   = {044013},
  year    = {2008}
}

@article{quinn1997,
  author  = {Quinn, Theodore C. and Wald, Robert M.},
  title   = {Axiomatic approach to electromagnetic and gravitational radiation reaction of particles in curved spacetime},
  journal = {Phys. Rev. D},
  volume  = {56},
  pages   = {3381},
  year    = {1997}
}

@article{mino1997,
  author  = {Mino, Yasushi and Sasaki, Misao and Tanaka, Takahiro},
  title   = {Gravitational radiation reaction to a particle motion},
  journal = {Phys. Rev. D},
  volume  = {55},
  pages   = {3457},
  year    = {1997}
}

@article{mino2003,
  author  = {Mino, Yasushi},
  title   = {Perturbative approach to an orbital evolution around a supermassive black hole},
  journal = {Phys. Rev. D},
  volume  = {67},
  pages   = {084027},
  year    = {2003}
}

@article{hinderer2008,
  author  = {Hinderer, Tanja and Flanagan, {\'E}anna {\'E}.},
  title   = {Two-timescale analysis of extreme mass ratio inspirals in {K}err spacetime: {O}rbital motion},
  journal = {Phys. Rev. D},
  volume  = {78},
  pages   = {064028},
  year    = {2008}
}

@article{miller2021,
  author  = {Miller, Jeremy and Pound, Adam},
  title   = {Two-timescale evolution of extreme-mass-ratio inspirals: Waveform generation scheme for quasicircular orbits in {S}chwarzschild spacetime},
  journal = {Phys. Rev. D},
  volume  = {103},
  pages   = {064048},
  year    = {2021}
}

@article{wardell2023,
  author  = {Wardell, Barry and Pound, Adam and Warburton, Niels and Miller, Jeremy and Durkan, Leanne and Le Tiec, Alexandre},
  title   = {Gravitational waveforms for compact binaries from second-order self-force theory},
  journal = {Phys. Rev. Lett.},
  volume  = {130},
  pages   = {241402},
  year    = {2023}
}

@article{upton2026,
  author  = {Upton, Samuel D. and Wardell, Barry and Pound, Adam and Warburton, Niels and Barack, Leor},
  title   = {Effective source for second-order self-force calculations: Quasicircular orbits in {S}chwarzschild spacetime},
  journal = {Phys. Rev. D},
  volume  = {113},
  pages   = {064013},
  year    = {2026}
}

@article{wittek2024,
  author        = {Wittek, Nikolas A. and others},
  title         = {Worldtube excision method for intermediate-mass-ratio inspirals: Self-consistent evolution in a scalar-charge model},
  journal       = {Phys. Rev. D},
  volume        = {110},
  pages         = {084023},
  year          = {2024},
  eprint        = {2403.08864},
  archivePrefix = {arXiv},
  primaryClass  = {gr-qc}
}

@article{diener2012,
  author  = {Diener, Peter and Vega, Ian and Wardell, Barry and Detweiler, Steven},
  title   = {Self-consistent orbital evolution of a particle around a {S}chwarzschild black hole},
  journal = {Phys. Rev. Lett.},
  volume  = {108},
  pages   = {191102},
  year    = {2012}
}

@article{vega2008,
  author  = {Vega, Ian and Detweiler, Steven},
  title   = {Regularization of fields for self-force problems in curved spacetime: Foundations and a time-domain application},
  journal = {Phys. Rev. D},
  volume  = {77},
  pages   = {084008},
  year    = {2008}
}

@article{barackpound2019,
  author  = {Barack, Leor and Pound, Adam},
  title   = {Self-force and radiation reaction in general relativity},
  journal = {Rep. Prog. Phys.},
  volume  = {82},
  pages   = {016904},
  year    = {2019}
}

@article{dw2003,
  author        = {Detweiler, Steven and Whiting, Bernard F.},
  title         = {Self-force via a {G}reen's function decomposition},
  journal       = {Phys. Rev. D},
  volume        = {67},
  pages         = {024025},
  year          = {2003},
  eprint        = {gr-qc/0202086},
  archivePrefix = {arXiv}
}

@article{vega2011,
  author        = {Vega, Ian and Wardell, Barry and Diener, Peter},
  title         = {Effective source approach to self-force calculations},
  journal       = {Classical Quantum Gravity},
  volume        = {28},
  pages         = {134010},
  year          = {2011},
  eprint        = {1101.2925},
  archivePrefix = {arXiv},
  primaryClass  = {gr-qc}
}

@article{babak2017,
  author        = {Babak, Stanislav and Gair, Jonathan and Sesana, Alberto and Barausse, Enrico and others},
  title         = {Science with the space-based interferometer {LISA}. {V}: Extreme mass-ratio inspirals},
  journal       = {Phys. Rev. D},
  volume        = {95},
  pages         = {103012},
  year          = {2017},
  eprint        = {1703.09722},
  archivePrefix = {arXiv},
  primaryClass  = {gr-qc}
}

@article{amaro2023,
  author        = {Amaro-Seoane, Pau and others},
  title         = {Astrophysics with the {L}aser {I}nterferometer {S}pace {A}ntenna},
  journal       = {Living Rev. Relativity},
  volume        = {26},
  pages         = {2},
  year          = {2023},
  eprint        = {2203.06016},
  archivePrefix = {arXiv},
  primaryClass  = {astro-ph.CO}
}

@article{lindblom2008,
  author        = {Lindblom, Lee and Owen, Benjamin J. and Brown, Duncan A.},
  title         = {Model waveform accuracy standards for gravitational wave data analysis},
  journal       = {Phys. Rev. D},
  volume        = {78},
  pages         = {124020},
  year          = {2008},
  eprint        = {0809.3844},
  archivePrefix = {arXiv},
  primaryClass  = {gr-qc}
}

@article{lisa2025,
  author        = {{LISA Consortium Waveform Working Group}},
  title         = {Waveform modelling for the {L}aser {I}nterferometer {S}pace {A}ntenna},
  journal       = {Living Rev. Relativity},
  volume        = {28},
  pages         = {9},
  year          = {2025},
  eprint        = {2311.01300},
  archivePrefix = {arXiv},
  primaryClass  = {gr-qc}
}

@article{ppv2011,
  author        = {Poisson, Eric and Pound, Adam and Vega, Ian},
  title         = {The motion of point particles in curved spacetime},
  journal       = {Living Rev. Relativity},
  volume        = {14},
  pages         = {7},
  year          = {2011},
  eprint        = {1102.0529},
  archivePrefix = {arXiv},
  primaryClass  = {gr-qc}
}

@article{hughes2005,
  author        = {Hughes, Scott A. and Drasco, Steve and Flanagan, {\'E}anna {\'E}. and Franklin, Joel},
  title         = {Gravitational radiation reaction and inspiral waveforms in the adiabatic limit},
  journal       = {Phys. Rev. Lett.},
  volume        = {94},
  pages         = {221101},
  year          = {2005},
  eprint        = {gr-qc/0504015},
  archivePrefix = {arXiv}
}

@article{isoyama2022,
  author        = {Isoyama, Soichiro and Fujita, Ryuichi and Chua, Alvin J. K. and Nakano, Hiroyuki and Pound, Adam and Sago, Norichika},
  title         = {Adiabatic waveforms from extreme-mass-ratio inspirals: An analytical approach},
  journal       = {Phys. Rev. Lett.},
  volume        = {128},
  pages         = {231101},
  year          = {2022},
  eprint        = {2111.05288},
  archivePrefix = {arXiv},
  primaryClass  = {gr-qc}
}

@article{warburton2021,
  author        = {Warburton, Niels and Pound, Adam and Wardell, Barry and Miller, Jeremy and Durkan, Leanne},
  title         = {Gravitational-wave energy flux for compact binaries through second order in the mass ratio},
  journal       = {Phys. Rev. Lett.},
  volume        = {127},
  pages         = {151102},
  year          = {2021},
  eprint        = {2107.01298},
  archivePrefix = {arXiv},
  primaryClass  = {gr-qc}
}

@article{warburton2012,
  author        = {Warburton, Niels and Akcay, Sarp and Barack, Leor and Gair, Jonathan R. and Sago, Norichika},
  title         = {Evolution of inspiral orbits around a {S}chwarzschild black hole},
  journal       = {Phys. Rev. D},
  volume        = {85},
  pages         = {061501},
  year          = {2012},
  eprint        = {1111.6908},
  archivePrefix = {arXiv},
  primaryClass  = {gr-qc}
}

@article{lynch2022,
  author        = {Lynch, Philip and van de Meent, Maarten and Warburton, Niels},
  title         = {Eccentric self-forced inspirals into a rotating black hole},
  journal       = {Classical Quantum Gravity},
  volume        = {39},
  pages         = {145004},
  year          = {2022},
  eprint        = {2112.05651},
  archivePrefix = {arXiv},
  primaryClass  = {gr-qc}
}

@article{osburn2016,
  author        = {Osburn, Thomas and Warburton, Niels and Evans, Charles R.},
  title         = {Highly eccentric inspirals into a black hole},
  journal       = {Phys. Rev. D},
  volume        = {93},
  pages         = {064024},
  year          = {2016},
  eprint        = {1511.01498},
  archivePrefix = {arXiv},
  primaryClass  = {gr-qc}
}

@article{cunningham2025,
  author        = {Cunningham, K. and Kavanagh, C. and Pound, Adam and Trestini, D. and Warburton, Niels and Neef, J.},
  title         = {Gravitational memory: New results from post-{N}ewtonian and self-force theory},
  journal       = {Classical Quantum Gravity},
  volume        = {42},
  pages         = {135009},
  year          = {2025},
  note          = {Addendum: Classical Quantum Gravity \textbf{42}, 199401 (2025)},
  eprint        = {2410.23950},
  archivePrefix = {arXiv},
  primaryClass  = {gr-qc}
}

@article{pound2010,
  author  = {Pound, Adam},
  title   = {Self-consistent gravitational self-force},
  journal = {Phys. Rev. D},
  volume  = {81},
  pages   = {024023},
  year    = {2010},
  doi     = {10.1103/PhysRevD.81.024023}
}

@article{zenginoglu2008,
author        = {Zengino\u{g}lu, An{\i}l},
title         = {Hyperboloidal foliations and scri-fixing},
journal       = {Classical and Quantum Gravity},
volume        = {25},
pages         = {145002},
year          = {2008},
eprint        = {0712.4333},
archivePrefix = {arXiv},
primaryClass  = {gr-qc}
}

@article{baracklousto2005,
  author        = {Barack, Leor and Lousto, Carlos O.},
  title         = {Perturbations of {Schwarzschild} black holes in the {Lorenz} gauge: Formulation and numerical implementation},
  journal       = {Phys. Rev. D},
  volume        = {72},
  pages         = {104026},
  year          = {2005},
  eprint        = {gr-qc/0510019},
  archivePrefix = {arXiv}
}

@article{baracksago2007,
  author        = {Barack, Leor and Sago, Norichika},
  title         = {Gravitational self-force on a particle in circular orbit around a {Schwarzschild} black hole},
  journal       = {Phys. Rev. D},
  volume        = {75},
  pages         = {064021},
  year          = {2007},
  eprint        = {gr-qc/0701069},
  archivePrefix = {arXiv}
}

@article{dolanbarack2013,
  author        = {Dolan, Sam R. and Barack, Leor},
  title         = {Self-force via $m$-mode regularization and {2+1D} evolution. {III}. {G}ravitational field on {Schwarzschild} spacetime},
  journal       = {Phys. Rev. D},
  volume        = {87},
  pages         = {084066},
  year          = {2013},
  eprint        = {1211.4586},
  archivePrefix = {arXiv},
  primaryClass  = {gr-qc}
}

@article{iglesias2026,
  author        = {Iglesias, H. L. and Durkan, L. and Shoemaker, D. M.},
  title         = {Hybridization of second-order gravitational self-force and numerical relativity waveforms for quasicircular and nonspinning black hole binaries},
  journal       = {Phys. Rev. D},
  volume        = {114},
  pages         = {044070},
  year          = {2026},
  doi           = {10.1103/26wy-s7tf},
  eprint        = {2510.11685},
  archivePrefix = {arXiv},
  primaryClass  = {gr-qc}
}

@unpublished{companionPRD,
  author = {Yan, Cheng-hao and Wu, Han and He, Jian-hua},
  title  = {Long-Term Self-Consistent Self-Force Evolution of Scalar-Charge Inspirals in {Schwarzschild} Spacetime: A $(1+1)$-Dimensional Time-Domain Effective-Source Framework},
  note   = {companion paper, submitted to Phys.\ Rev.\ D},
  year   = {2026}
}

\end{document}